\documentclass[9pt,conference]{IEEEtran}
\IEEEoverridecommandlockouts

\usepackage{cite}
\usepackage{amsmath,amssymb,amsfonts}
\usepackage{siunitx}
\usepackage{algorithmic}
\usepackage{graphicx}
\usepackage{textcomp}
\usepackage{xcolor}
\definecolor{darkblue}{RGB}{0,10,150}
\usepackage{enumitem}

\usepackage{url}
\usepackage{algorithm2e}
\RestyleAlgo{ruled}
\usepackage[colorinlistoftodos]{todonotes}
\usepackage{adjustbox}
\usepackage{makecell}
\usepackage{booktabs}
\usepackage{multirow}
\usepackage{bbm}
\usepackage{subfig}
\usepackage[flushleft]{threeparttable}
\usepackage{pifont}
\usepackage[hidelinks]{hyperref}
\usepackage{soul}

\newcommand{\rev}[1]{#1}

\makeatletter
\renewcommand{\endthebibliography}{
  \def\@noitemerr{\@latex@warning{Empty `thebibliography' environment}}
  \endlist}
\makeatother

\begin{document}

\title{
SparseHBF: Efficient KV Management for Native Sparse Attention on High-Bandwidth Flash
}

\author{
Yifan Zhou$^{1*}$, Tongbin Zhao$^{1*}$, Shuzhang Zhong$^{1}$, Zizhuo Fu$^{1}$, Tenghao Zhao$^{1}$, Weikai Xu$^{2}$, Meng Li$^{1}$\\
$^{1}$School of Integrated Circuits, Peking University, Beijing, China\\
$^{2}$The Hong Kong University of Science and Technology, Hong Kong\\
\thanks{$^{*}$Equal contribution}
}

\maketitle

\begin{abstract}

Native sparse attention has emerged as a mainstream approach to reduce computation and memory traffic in long-context large language model (LLM) inference, yet it creates substantial key-value (KV) cache capacity demands under high concurrency. High-bandwidth flash (HBF) offers terabyte-scale near-GPU storage, but deploying sparse attention models on HBF faces three critical challenges: slow HBF writes block concurrent reads and cannot be amortized by sparse accesses; fine-grained indexer key pages create severe load imbalance across flash planes; and dynamic sparse selection produces skewed read patterns that leave most planes idle.
We present SparseHBF, a KV management system for native sparse attention models on HBF-backed decode nodes. SparseHBF introduces three techniques. First, Prefill-Guided Selective KV Write uses selection statistics from prefill to write only frequently selected KV entries to HBF, reducing write-induced blocking. Second, Request-Aware Indexer Striping allocates dedicated stripes to each request so that its indexer keys spread evenly across planes and are read in parallel. Third, Opportunistic Layer-Lookahead KV Prefetching exploits the locality of KV selection across layers and decoding steps, using idle read slots to prefetch KV entries that subsequent layers are likely to select.
\rev{We evaluate SparseHBF through trace-driven simulation on four production models. SparseHBF improves throughput over HBFlex by $2.06\times$ on average and by up to $25.2\times$, and outperforms H3, FlashAccel, and SPLASH by $2.36$--$7.13\times$ on average.}
\par
\end{abstract}


\section{Introduction}
Long-context large language models (LLMs) have enabled complex tasks across domains such as multi-turn interactions \cite{sirdeshmukh2025multichallenge,yi2025surveyMultiTurnDialogue}, agents \cite{park2023generativeagents,wang2023voyager}, and long-context processing \cite{bai-etal-2024-longbench,liu2023lostmiddlelanguagemodels}, with contexts now routinely reaching hundreds of thousands or even millions of tokens. However, the $O(n^2)$ computational complexity of full attention becomes prohibitive at these scales, resulting in excessive computation and memory traffic that prevent inference systems from meeting latency targets. To address this challenge, native sparse attention (NSA) \cite{yuan2025nativesparseattention} has emerged as a mainstream approach in production serving systems. Unlike training-free sparse methods \cite{tang2024quest,chen2024arkvale} that apply heuristic pruning at inference time, NSA incorporates sparse attention mechanisms directly into model training. This allows models to learn which KV entries are intrinsically important, selecting only a small fraction while preserving inference quality. Recent production models such as DeepSeek-V4 \cite{deepseekai2026deepseekv4}, Qwen3.8-Next \cite{qiu2026designqwen38nextarchitectureevaluation}, and MiniMax-M3 \cite{lai2026minimaxsparseattention} have all adopted NSA to enable efficient long-context inference.

\begin{figure}[t]
    \centering
    \includegraphics[width=\columnwidth]{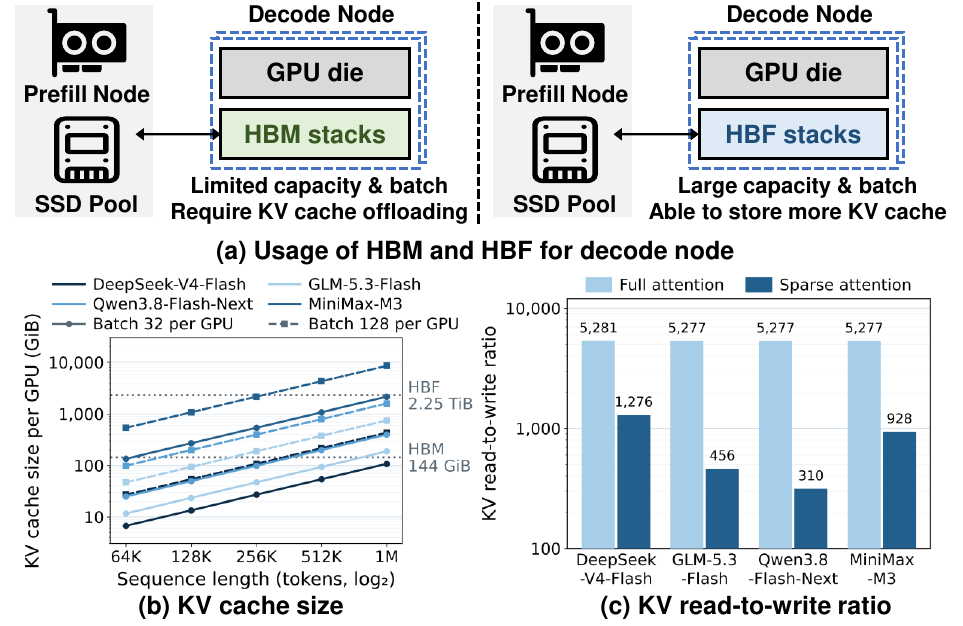}
    \caption{\rev{(a) Usage of HBM and HBF for decode node. (b) KV cache size. (c) KV read-to-write ratio on the FreeInference trace \cite{nixon2026freeInference}.}}
    \label{fig:intro}
\end{figure}

Meanwhile, long contexts combined with high user concurrency create unprecedented KV cache capacity demands.
\rev{In widely deployed prefill-decode (P/D) disaggregated serving \cite{qin2025mooncake}, this demand falls on decode nodes: prefill nodes compute the KV cache of prompts and transfer it to decode nodes, which hold it until the requests finish.}
\rev{At a million tokens, the KV cache of a single request takes a few to tens of GiB, and a decode node must serve hundreds of concurrent requests.}
As Fig.~\ref{fig:intro}(b) shows, high-bandwidth memory (HBM) alone cannot meet these demands due to its limited capacity per GPU. To address this capacity gap, high-bandwidth flash (HBF) has emerged by stacking flash dies within the GPU package via advanced interconnect technology \cite{Ma2026challenges4llm,Son2026exploringHBF,kyung2026hbf4KVcaches}. HBF offers terabyte-scale near-GPU storage with read bandwidth approaching HBM, dramatically expanding the KV cache capacity tier.
\rev{As Fig.~\ref{fig:intro}(a) shows, an HBM-only decode node has limited capacity and batch size and must offload KV cache to SSD, whereas an HBF-backed decode node keeps more KV cache on-package and serves larger batches.}

However, serving NSA models on HBF raises three challenges.
First, slow HBF writes block reads. An HBF program takes about 19$\times$ longer than a read, and a plane that is programming cannot serve reads \cite{zhong2026hbflex,Son2026exploringHBF}.
\rev{Full attention reads every KV entry at each decoding step, which amortizes the write cost. NSA reads only a small selected subset, which lowers the read-to-write ratio by 4--17$\times$, as shown in Fig.~\ref{fig:intro}(c). Thus, the KV continuously arriving from prefill nodes can become a bottleneck.}
\rev{Worse, these KV writes are dynamic and bursty, which can make this problem even more severe.}
Second, fine-grained indexer key pages make indexer reads imbalanced.
\rev{NSA models often compress each block of tokens (e.g., 4 tokens in DeepSeek-V4 \cite{deepseekai2026deepseekv4}) into one low-dimensional indexer key, which is far smaller than the main KV.}
\rev{Because indexer keys share the logical page mapping of the main KV, an indexer key page is much smaller than a main KV page.}
Under PagedAttention \cite{kwon2023pagedAttention}, the pages of concurrent requests are interleaved, and each small indexer key page falls on a single plane, so a few busy planes bound every indexer read.
Third, sparse KV selection leaves HBF bandwidth underused. The pages chosen by the top-k selector change at every step and spread unevenly across planes, so most planes stay idle while the busiest one finishes.

Existing HBF systems do not address these challenges.
\rev{HBFlex \cite{zhong2026hbflex} and FlashAccel \cite{wang2026flashaccel} are designed for full attention, so they handle neither the indexer key reads nor the low bandwidth utilization of sparsely selected KV.}
\rev{SPLASH \cite{jonnalagadda2026splash} is designed for training-free sparse attention: it scores KV pages by their centroids and caps the pages selected on each plane, replacing the excess pages with others to balance HBF reads.}
This approach does not fit NSA models, whose selector is learned during training.
\rev{SPLASH also allocates KV to each request in coarse superblocks, i.e., groups of erase blocks across planes that are allocated and reclaimed as a unit, which wastes space when partially filled.}

We present SparseHBF, a KV management system for NSA models on HBF-backed decode nodes, with one technique for each challenge.
\rev{\emph{Prefill-Guided Selective KV Write} counts how often each KV entry is selected during prefill and writes only the most frequently selected entries to HBF, cutting the programs that block reads.}
\rev{The full KV cache is kept in SSD, so a less frequently selected entry that is not in HBF is read from SSD, keeping inference lossless.}
\emph{Request-Aware Indexer Striping} allocates dedicated stripes, i.e., HBF pages at the same offset across planes, to each request, so the indexer keys of a request spread evenly over planes. \emph{Opportunistic Layer-Lookahead KV Prefetching} exploits the locality of KV selection across layers and decoding steps. It fills idle read slots with pages that subsequent layers are likely to select and stages them in DRAM, without adding read rounds to the current layer.
\rev{Our evaluation on four production models shows that SparseHBF improves throughput over HBFlex by $2.06\times$ on average and by up to $25.2\times$.}

The main contributions of this work are as follows:
\begin{enumerate}
    \item We identify three challenges of serving NSA models on HBF: slow writes that block reads, imbalanced indexer key reads caused by fine-grained pages, and low bandwidth utilization caused by sparse KV selection.

    \item We propose SparseHBF, a KV management system comprising prefill-guided selective KV write, request-aware indexer striping, and opportunistic layer-lookahead KV prefetching.

    \item \rev{We evaluate SparseHBF through trace-driven simulation on four models and demonstrate that SparseHBF improves throughput over HBFlex by $2.06\times$ on average and by up to $25.2\times$.}
\end{enumerate}

\section{Background}
\subsection{Sparse Attention for Long-Context LLM Inference}
Long-context inference \cite{bai-etal-2024-longbench,liu2023lostmiddlelanguagemodels} has become a key capability of large language models (LLMs), but attention computation and Key-Value (KV) cache accesses grow with context length and become decoding bottlenecks.
Sparse attention \cite{zhang2023H2O,xiao2024streamingLLM,tang2024quest,chen2024arkvale} reduces the number of attended tokens at each decoding step.
\textbf{Eviction-based} methods \cite{xiao2024streamingLLM,zhang2023H2O} drop the KV entries of unimportant tokens, which cannot be recovered if they become important later \cite{tang2024quest}.
\textbf{Selection-based} methods \cite{chen2024arkvale,tang2024quest} summarize historical tokens into compact index keys and dynamically select the tokens most relevant to the current query.
Leading open-weight LLMs such as DeepSeek-V4 \cite{deepseekai2026deepseekv4} and Qwen3.8-Next \cite{qiu2026designqwen38nextarchitectureevaluation} integrate selection-based sparse attention into training.
Such models are known as NSA models.

\begin{figure}[t]
    \centering
    \includegraphics[width=\columnwidth]{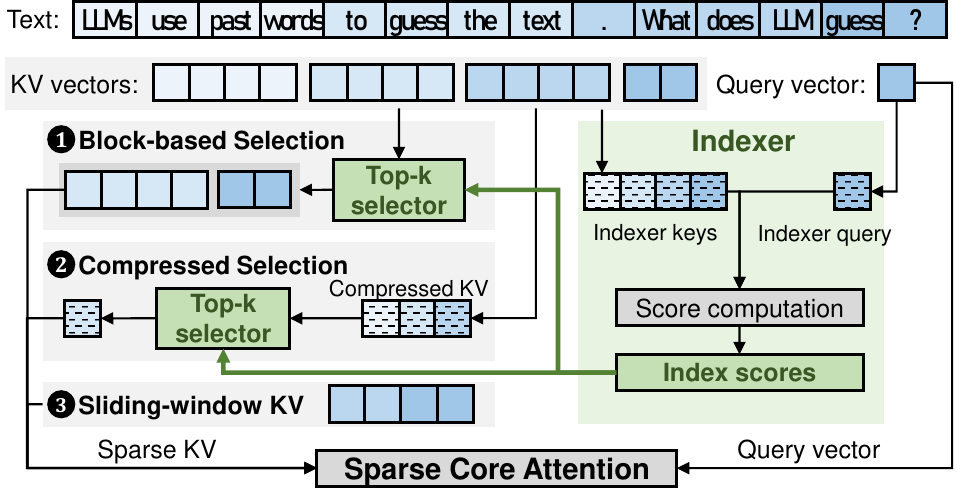}
    \caption{Selection-based sparse attention.}
    \label{fig:sparse-attention}
\end{figure}

As illustrated in Fig.~\ref{fig:sparse-attention}, an indexer maps each block of KV vectors to a compressed indexer key and scores it against the indexer query.
A top-k selector then picks the highest-scoring blocks, whose KV is used in sparse core attention.
Different models use different selection schemes.
Qwen3.8-Next uses \ding{182} \textbf{block-based selection}, which directly selects the original KV entries of the chosen blocks.
DeepSeek-V4 uses \ding{183} \textbf{compressed selection}, which compresses each KV block into a single entry to reduce storage and memory traffic.
DeepSeek-V4 also adds \ding{184} \textbf{sliding-window KV} for finer-grained attention over nearby tokens.

\subsection{High-Bandwidth Flash Basics}
\begin{figure}[t]
    \centering
    \includegraphics[width=\columnwidth]{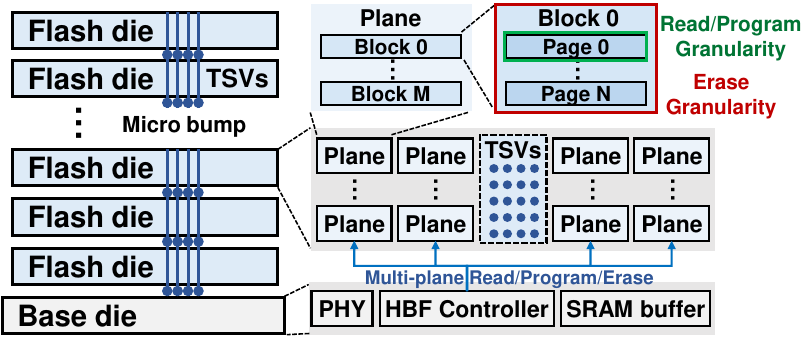}
    \caption{Structure of HBF stack.}
    \label{fig:hbf-structure}
\end{figure}

High-Bandwidth Flash (HBF) has been proposed to expand memory capacity near GPUs, as high-bandwidth memory (HBM) becomes hard to scale \cite{kyung2026hbf4KVcaches,Son2026exploringHBF,Ma2026challenges4llm}. As shown in Fig.~\ref{fig:hbf-structure}, HBF stacks multiple NAND flash dies above a base die, connected by through-silicon vias (TSVs). Each flash die contains multiple planes, which are organized into blocks of pages. The base die provides the host interface, with independent channels accessing separate sets of NAND dies. By combining the high density of NAND flash with die stacking and advanced packaging, HBF offers much greater capacity than HBM with comparable aggregate read bandwidth.

HBF supports three NAND operations: read, program, and erase. Reads have low latency, while programs and erases take longer and consume write endurance. High read bandwidth therefore requires data placement that exploits independent-plane parallelism and scheduling that limits program and erase interference.

\section{Motivation}

HBF relieves the KV capacity bottleneck of high-concurrency serving, but serving NSA models on HBF raises three challenges for conventional KV management.

\subsection{Challenge 1: Slow HBF Writing Blocks HBF Reading.}

An HBF program takes about \SI{75}{\micro\second}, roughly 19$\times$ longer than a \SI{4}{\micro\second} read, and a plane that is programming cannot serve reads.
During serving, the KV cache of new requests keeps arriving from prefill nodes, and writing it into HBF blocks reads of model weights and existing KV cache on the same dies.

\rev{With full attention, this cost is acceptable: the KV cache of a request is written once but read at every decoding step, giving a high read-to-write ratio (Fig.~\ref{fig:intro}(c)), and HBF suits such data \cite{kyung2026hbf4KVcaches}.}
NSA models break this assumption, because their top-k selector reads only a few KV entries per step; for example, Qwen3.8-Next\cite{qiu2026designqwen38nextarchitectureevaluation} and MiniMax-M3\cite{lai2026minimaxsparseattention} select at most 2k tokens per query.
The read-to-write ratio drops sharply, so writes are no longer amortized and take up a larger share of decoding time.

\begin{figure}[t]
    \centering
    \includegraphics[width=\columnwidth]{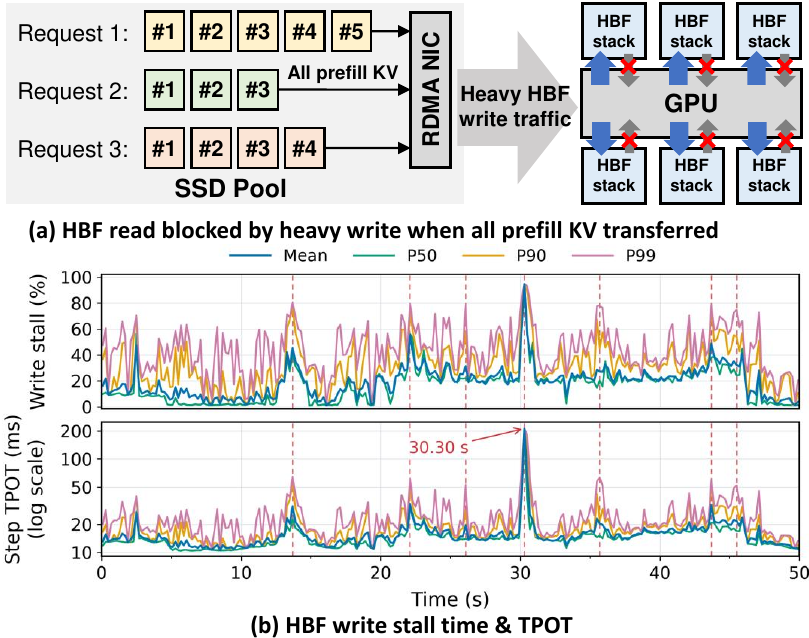}
    \caption{(a) Slow HBF Writing Blocks HBF Reading. (b) Write-stall ratio and TPOT in a 50~s window of the FreeInference trace \cite{nixon2026freeInference}, serving DeepSeek-V4-Flash on 32 GPUs at QPS~=~256. }
    \label{fig:write-stall}
\end{figure}

The problem is worst under high concurrency, when bursts of writes stall reads on the critical path.
\rev{Fig.~\ref{fig:write-stall}(b) shows that TPOT closely follows the write-stall ratio, i.e., the share of step time in which reads on the critical path wait for HBF programs.}
At 30.30~s, a burst of long requests arrives: after prefix-cache hits, 57 of them still need to write more than 64K tokens of KV cache each, over 20~GB in total.
Write stalls then take over 90\% of the step time, and TPOT exceeds 200~ms, far above the window average of about 15~ms.
An HBF system for NSA models must therefore minimize the impact of slow writes on reads.

\subsection{Challenge 2: Fine-grained Indexer Key Pages Create Read Imbalance.}

Paged attention \cite{kwon2023pagedAttention,prabhu2025vattention} divides the KV cache into fixed-size pages allocated on demand and is widely used in LLM serving.
Existing frameworks \cite{kwon2023vllm,vllm_ascend,vllm_deepseek_v32_2025} have extended it to NSA models, but cannot fully exploit the parallel bandwidth across HBF planes.
For example, in vLLM \cite{vllm_deepseek_v32_2025}, indexer keys and the main KV cache use separate buffers but share one logical page mapping with 64 tokens per page.
However, their physical page sizes differ widely: in Qwen3.8-Flash-Next \cite{qiu2026designqwen38nextarchitectureevaluation} with \rev{FP8 KV precision}, an indexer key page takes only 2~KiB, 32$\times$ smaller than a 64~KiB main KV page.

\begin{figure}[t]
    \centering
    \includegraphics[width=\columnwidth]{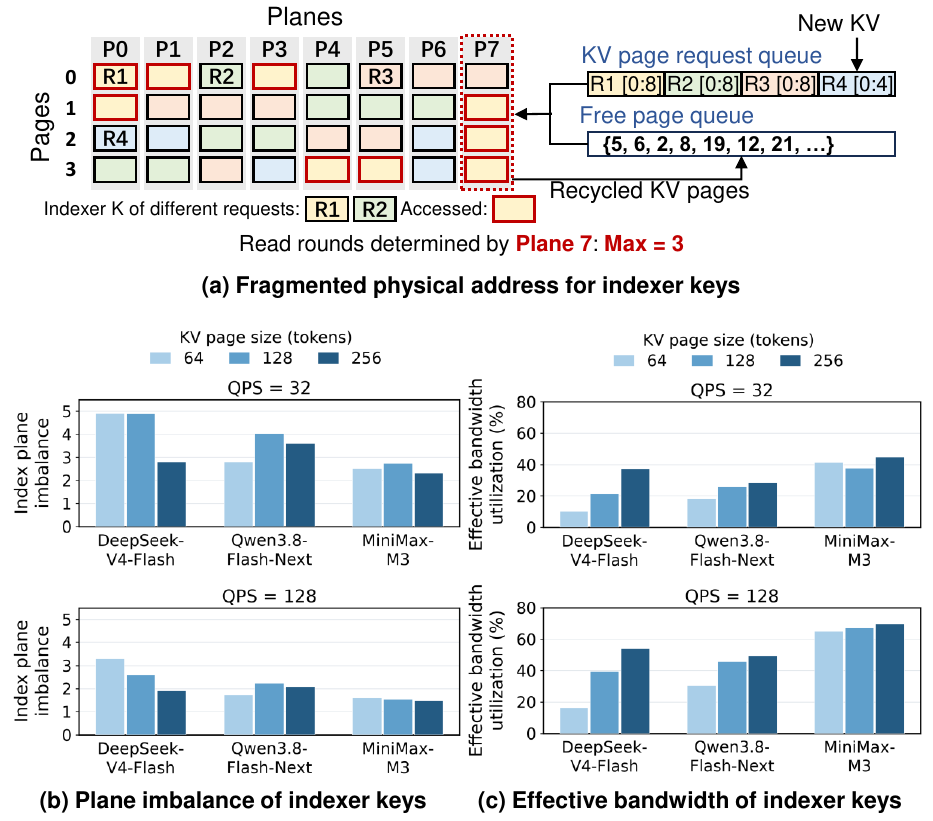}
    \caption{(a) \rev{Plane load imbalance (max/mean)} of indexer keys from fine-grained paged attention arrangement. (b,c) FreeInference trace \cite{nixon2026freeInference} evaluation for indexer keys on 32 GPUs with HBF.}
    \label{fig:indexer-imbalance}
\end{figure}

Concurrent scheduling and the reuse of \rev{released} space leave the pages of different requests fragmented and interleaved in HBF. The HBF address mapping places consecutive 4~KiB HBF pages on different planes, so a main KV page still spans 16 planes, whereas an indexer key page falls on a single plane.
Each decoding step reads all indexer keys of the running requests, but these keys are spread unevenly across planes (Fig.~\ref{fig:indexer-imbalance}(a,b)), so the busiest plane bounds the read time.
With 64-token pages at QPS~=~32, indexer reads achieve only 10--41\% of the peak HBF read bandwidth (Fig.~\ref{fig:indexer-imbalance}(c)).

\rev{Although higher QPS increases batch size and mitigates this phenomenon, indexer key distribution still shows significant imbalance even at QPS~=~128. Larger pages coarsen prefix-cache matching and cause extra KV recomputation \cite{zhong2026hbflex}.}
HBF therefore needs placement that spreads indexer keys of each request evenly across planes.

\subsection{Challenge 3: Sparse KV Selection Leads to Low Bandwidth Utilization.}

Unlike indexer keys, the main KV cache is read sparsely: each step fetches only the entries chosen by the top-k selector, and the choice changes every step.
\rev{Even if the main KV cache is placed evenly, the selected pages spread unevenly across planes.}
\rev{Since each plane reads one page per round, the plane with the most selected pages determines the number of read rounds.}

\begin{figure}[t]
    \centering
    \includegraphics[width=\columnwidth]{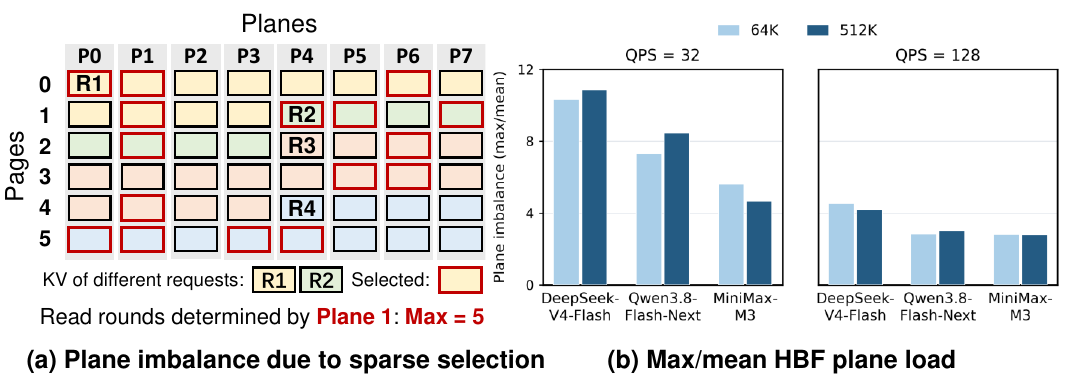}
    \caption{\rev{Plane load imbalance (max/mean)} of sparse main KV reads, defined as the busiest-plane load divided by the average load over all planes (1 means perfectly balanced), averaged over read events.}
    \label{fig:plane-imbalance}
\end{figure}

As shown in Fig.~\ref{fig:plane-imbalance}, at QPS~=~32 the busiest plane carries 4.7--10.9$\times$ the average load, so most planes stay idle while it finishes.
Higher QPS merges more requests into each read and lowers the ratio, but it remains 2.8--4.6$\times$ at QPS~=~128.

Placement cannot remove this imbalance: prefill statistics identify hot entries but not which of them a future step selects together, and moving KV at runtime is too costly.
The selection, however, is not random.
In real selector traces of the four models with 64K and 512K contexts, 54--74\% of the entries selected by a query are selected again by the next query of the same layer, and adjacent sparse layers share 18--41\% of their selections (Jaccard similarity).
A random selection of the same size would retain only about 3\% at 64K and less than 1\% at 512K.
\rev{This locality makes part of future selections predictable, so HBF needs a read-side scheme that uses the planes left idle in each read to fetch KV that later layers or steps are likely to select.}

\section{SparseHBF}
\subsection{Overview}

SparseHBF is a KV management system for native sparse attention models on HBF-backed decode nodes. It addresses the three challenges with three techniques: Prefill-Guided Selective KV Write, Request-Aware Indexer Striping, and Opportunistic Layer-Lookahead KV Prefetching.

\begin{figure}[t]
    \centering
    \includegraphics[width=\columnwidth]{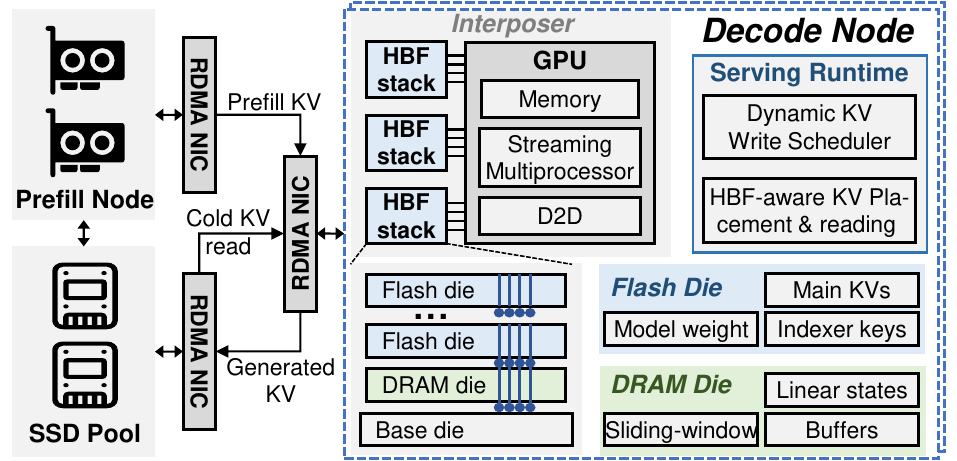}
    \caption{Overview of SparseHBF.}
    \label{fig:overview}
\end{figure}

Fig.~\ref{fig:overview} illustrates the system architecture. We adopt a prefill-decode disaggregated architecture, where decode nodes use HBF to store the large KV cache of high-concurrency serving, SSDs provide cold KV storage and offloading, and nodes are connected via RDMA. Each HBF stack is augmented with a DRAM die, which buffers transient data such as activations and HBF read/write data, and stores frequently written data with low read-to-write ratios, such as the sliding-window KV of DeepSeek-V4 \cite{deepseekai2026deepseekv4} and the linear attention state (Gated DeltaNet \cite{yang2025gateddeltanetworks}) of Qwen3.8-Next \cite{qiu2026designqwen38nextarchitectureevaluation}. HBF itself stores model weights, indexer keys, and main KV cache.

\subsection{Prefill-Guided Selective KV Write}

\begin{figure}[t]
    \centering
    \includegraphics[width=\columnwidth]{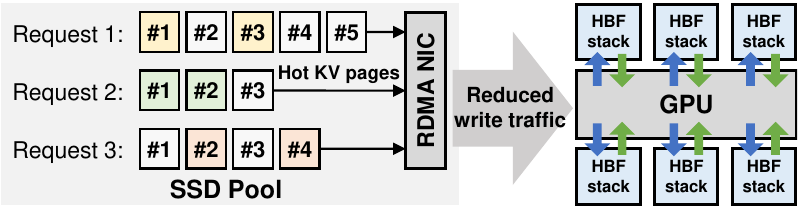}
    \caption{Prefill-Guided Selective KV Write.}
    \label{fig:selective-write}
\end{figure}

To reduce the write traffic identified in Challenge 1, Prefill-Guided Selective KV Write writes only the hot part of the KV cache to HBF. As shown in Fig.~\ref{fig:selective-write}, at the end of prefill we aggregate the token indices selected by the indexer across prefill queries and compute a selection frequency for each KV entry, separately for each layer. To better approximate the selection during decoding, later prompt queries receive higher weights: we consider the selections of the last 1024 tokens, doubling the weight every 128 tokens.

Only the KV entries with the highest frequencies, together with their token positions, are transmitted to the decode node and written to HBF. This avoids writing the entire main KV cache, substantially reducing program operations and their blocking of reads. The write ratio is chosen dynamically for each request: SparseHBF picks the ratio that minimizes the estimated sum of the program time for the written KV and the SSD read time for the cold KV. Thus, under a light write load, more or even all of a request's KV is written to HBF.

Selective write is lossless: the complete KV cache remains in SSD, so when the top-k selector picks an entry not written to HBF, the decode node reads it from SSD. KV entries generated during decoding are accumulated per request and written to HBF once they fill a stripe (Section~\ref{sec:indexer-striping}), avoiding frequent small programs. The statistics add little overhead, because the indexer already computes the top-k selection of every prompt query during prefill; SparseHBF only accumulates the selected indices.

\subsection{Request-Aware Indexer Striping}
\label{sec:indexer-striping}

As discussed in Challenge 2, paged attention leaves the pages of different requests interleaved in HBF, which limits plane parallelism, especially for the small indexer key pages. SparseHBF therefore makes space allocation request-aware and replaces the logical page of paged attention with a coarser unit, the \emph{stripe}. A stripe consists of the HBF pages at the same offset across multiple planes of a die, so adjacent HBF pages in a stripe always reside on different planes. Following common-multiple memory management \cite{zhang2025jenda}, the stripe size is an integer multiple of both the indexer key and main KV page sizes, so each stripe holds a whole number of either page type without leaving fragments in the address space.

The GPU attaches the request ID and required capacity to each indexer key write, and the memory controller allocates dedicated stripes to each request and fills them in token order. Because each stripe belongs to exactly one request, indexer keys of different requests no longer interleave, and consecutive keys of a request land on different planes. When a request reads all its indexer keys during decoding, all planes serve them in parallel, making full use of HBF's inter-plane bandwidth. The stripe is only the unit of allocation and placement; reads are still issued at HBF page granularity according to actual demand.

\subsection{Opportunistic Layer-Lookahead KV Prefetching}

\begin{figure}[t]
    \centering
    \includegraphics[width=\columnwidth]{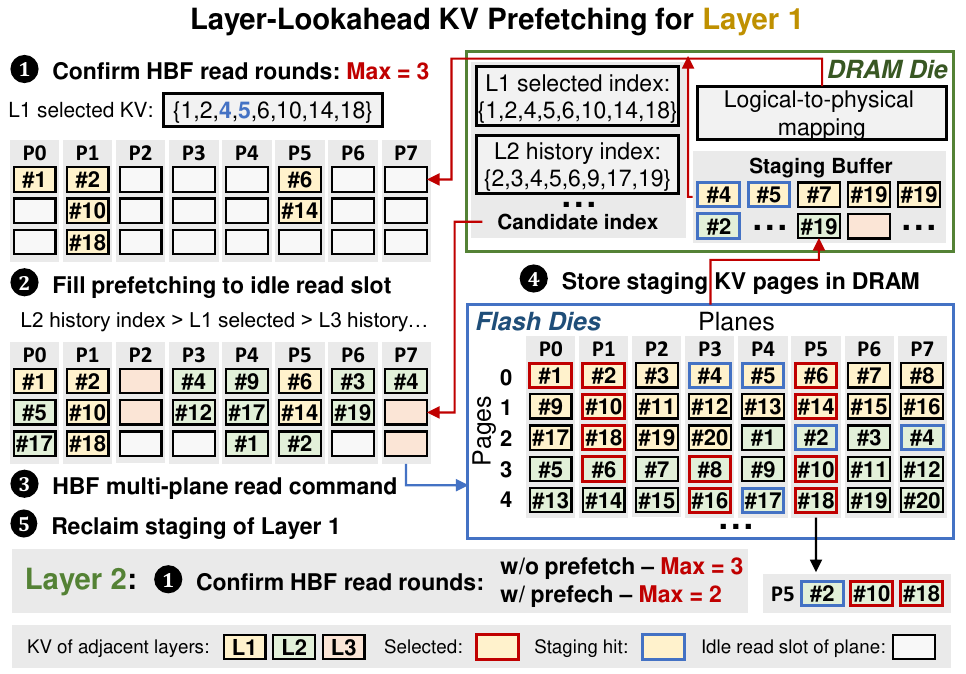}
    \caption{Example of Opportunistic Layer-Lookahead KV Prefetching.}
    \label{fig:layer-prefetch}
\end{figure}

As discussed in Challenge 3, since each plane reads one page at a time, the read rounds of sparse main KV reads equal the number of required pages on the busiest plane, so lightly loaded planes leave read slots idle. Opportunistic Layer-Lookahead KV Prefetching uses these slots to read main KV pages that subsequent layers are likely to need and stages them in the DRAM die, reducing the read rounds of those layers.

The key is to predict which KV entries subsequent layers will select, using the selection locality across decoding steps and layers shown in Challenge 3. Suppose a request is reading the main KV of layer $L$ in decoding step $q$. For each target layer $T$ among the next $l$ sparse attention layers, we use two candidate sources: \emph{History} candidates are the token positions selected by the same head of layer $T$ in step $q-1$, predicting that layer $T$ keeps its previous selection. \emph{Current} candidates are the token positions selected by layer $L$ in step $q$, predicting that subsequent layers select the same positions as the current layer.

Fig.~\ref{fig:layer-prefetch} shows the workflow for Layer 1. \ding{182} The system maps the positions chosen by the top-k selector of Layer 1 to HBF pages and looks them up in the DRAM staging buffer, which holds KV entries prefetched by earlier layers. Hits are used directly, and misses become HBF page reads, whose per-plane load determines the read rounds (3 in the figure) and the idle slots on each plane. \ding{183} For each target layer (Layer 2 and Layer 3), the system collects the History and then the Current candidates from the candidate index buffer, removes duplicates and already staged positions, and maps the rest to the target layer's own HBF pages. \ding{184} Candidate pages fill the idle slots in priority order: nearer target layers first, and History before Current candidates within each target layer. Prefetching therefore adds no read rounds to the current layer, and HBF serves the current demand and the prefetches with the same parallel reads. \ding{185} Prefetched pages are staged together with all their currently valid KV entries, so unpredicted entries in the same page can also be hit later. \ding{186} After Layer 1's attention completes, the system reclaims the staging space of its consumed KV entries.

When Layer 2 is processed, part of its demand is already staged, so its read rounds drop from 3 to 2 in the figure. Every layer repeats this process and records its selected token positions as its History candidates for the next decoding step.

\section{Evaluation}

\subsection{Experimental Setup}
\begin{table}[t]
\centering
\caption{Sparse attention configurations of the evaluated models.}
\label{tab:models}
\begin{adjustbox}{max width=\columnwidth}
\begin{tabular}{lcccc}
\toprule
\textbf{Model} & \makecell{\textbf{Sparse}\\\textbf{Attention}} & \makecell{\textbf{Sparse/Total}\\\textbf{Layers}} & \makecell{\textbf{Block Size}\\\textbf{(tokens)}} & \makecell{\textbf{Top-}$k$\\\textbf{(blocks)}} \\
\midrule
DeepSeek-V4-Flash~\cite{deepseekai2026deepseekv4}                        & Compressed + Sliding-window & 21/43 & 4   & 512 \\
Qwen3.8-Flash-Next~\cite{qiu2026designqwen38nextarchitectureevaluation} & Block-based & 12/48 & 4   & 512 \\
MiniMax-M3~\cite{lai2026minimaxsparseattention}                          & Block-based & 57/60 & 128 & 16  \\
GLM-5.3-Flash~\cite{glm5team2026glm5vibecodingagentic}                   & Block-based & 11/45 & 4   & 512 \\
\bottomrule
\end{tabular}
\end{adjustbox}
\end{table}

\begin{table}[t]
\centering
\caption{Workload traces. All statistics are averaged over requests.}
\label{tab:traces}
\begin{threeparttable}
\begin{tabular*}{\columnwidth}{@{\extracolsep{\fill}}lrr}
\toprule
\textbf{Trace} & \makecell{\textbf{Avg. Input}\\\textbf{Length}} & \makecell{\textbf{Avg. Output}\\\textbf{Length}} \\
\midrule
LongBench-64K\tnote{*} & 66K     & 512 \\
LongBench-512K\tnote{*} & 516K     & 478 \\
LongBench-Mixed\tnote{*} & 169K     & 494 \\
AgentX-full \cite{semianalysis2026agentx}     & 219K & 1,077 \\
FreeInference \cite{nixon2026freeInference}  & 32K  & 170 \\
\bottomrule
\end{tabular*}
\begin{tablenotes}
\footnotesize
\item[*] Tokens are measured with Qwen3.8-Flash-Next tokenizer. Counts under other models' tokenizers differ from them by less than 10\%.
\end{tablenotes}
\end{threeparttable}
\end{table}

\begin{figure*}[t]
    \centering
    \subfloat[Mean step TPOT (log scale; lower is better).\label{fig:e2e-tpot}]{\includegraphics[width=\textwidth]{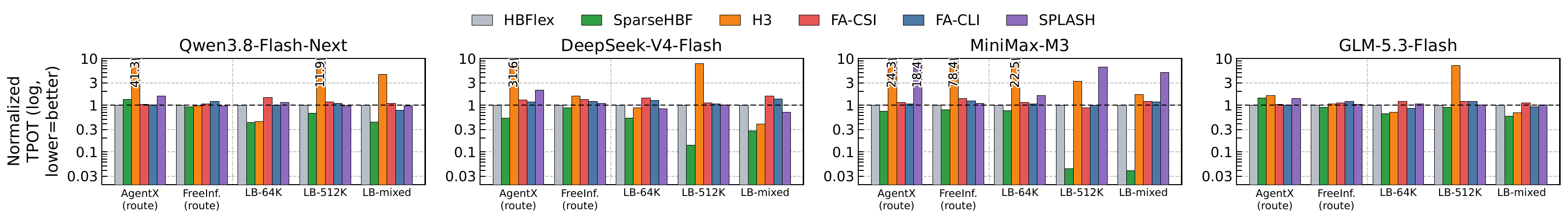}}\\
    \subfloat[System throughput.\label{fig:e2e-tput}]{\includegraphics[width=\textwidth]{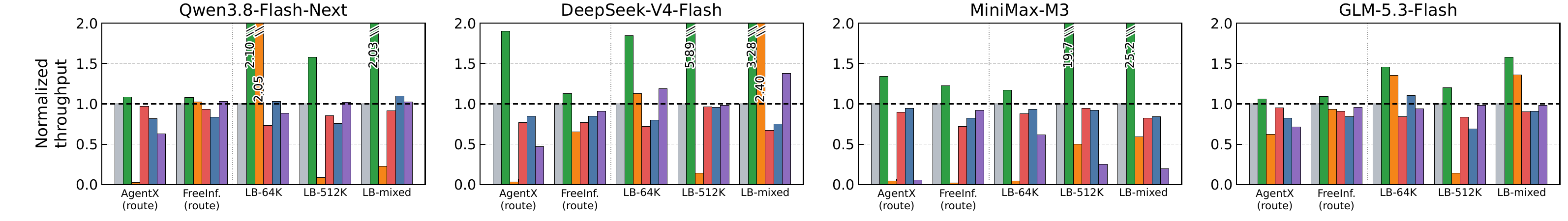}}
    \caption{\rev{End-to-end results at an offered QPS of 128, normalized to HBFlex of the same model and workload. The dashed line marks HBFlex $=1$. Bars above the axis limit are clipped and labelled with their value. AgentX and FreeInference use prefix-aware routing with prefix KV cache hit; LongBench workloads use round-robin routing without prefix cache. FreeInf.: FreeInference; LB: LongBench.}}
    \label{fig:e2e-throughput}
\end{figure*}

\begin{figure*}[t]
    \centering
    \includegraphics[width=\textwidth]{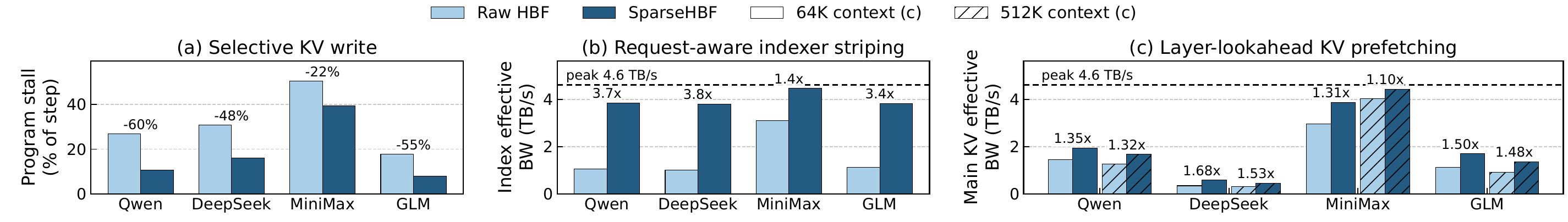}
    \caption{Effect of each technique. (a) Share of step time waiting for HBF programs, averaged over all workloads and QPS levels. (b) Effective bandwidth of reading indexer keys per GPU, geometric mean over workloads. (c) Effective bandwidth of reading main KV per GPU.}
    \label{fig:perf-analysis}
\end{figure*}

\textbf{Models and Workloads.}
We evaluate SparseHBF on four open-weight native sparse attention models shown in Table~\ref{tab:models}.
Each model is deployed on the 32-GPU system described below, using expert parallelism (EP=32) for the MoE layers and data parallelism (DP=32) for the remaining layers, including attention.
We use five workloads listed in Table~\ref{tab:traces}. Three are built from LongBench \cite{bai-etal-2024-longbench} with Poisson arrivals at a given QPS: 64K-token requests, 512K-token requests, and a mix of lengths sampled between 8K and 512K tokens. The other two are real-world long-context traces of coding and agentic tasks, AgentX-full \cite{semianalysis2026agentx} and FreeInference \cite{nixon2026freeInference} as released by \cite{liu2026prefixSim}. \rev{Since these traces release only arrival times and lengths, we use the selector characteristics measured on LongBench requests of similar lengths.}
\rev{For agentic workloads with significant prefix cache hit, we route requests to GPUs using prefix-aware routing that also balances live prompt tokens and active requests per GPU (with imbalance factor $\epsilon=0.1$), enabling cross-request prefix KV cache reuse.}

\textbf{Hardware Configuration.}
We model a serving system with 32 GPUs. Each GPU is an H100-class accelerator with 2,000 TFLOPS of peak compute. GPUs are connected by NVLink at 900 GB/s bidirectional, and each GPU has a 50 GB/s NIC for cross-node traffic such as KV transfer from prefill nodes. Each GPU package integrates 6 HBF stacks. Each stack contains 16 dies with 48 planes per die, and each plane holds 512 blocks of 256 pages with a page size of 4 KiB. The read, program, and erase latencies are \SI{4}{\micro\second}, \SI{75}{\micro\second}, and 10~ms, respectively. Each stack thus provides 768 GB/s for reads and 41 GB/s for programs, or about 4.6 TB/s and 246 GB/s per GPU. As described in the overview, each HBF stack is paired with a DRAM die of 3 GB and 128 GB/s.
Each GPU also accesses SSD at 50 GB/s, limited by its NIC. The SSD backs up the full KV cache and serves cold KV reads.

\textbf{Baselines.} We compare SparseHBF with five systems. \emph{HBFlex}~\cite{zhong2026hbflex}, denoted Raw HBF below, uses the same hardware as SparseHBF but pages KV conventionally and writes the full prompt KV to HBF. \emph{H3}~\cite{ha2026h3} keeps KV only in 72 GiB of HBM per GPU, next to 6 HBF stacks of 8 dies. \emph{FA-CSI} and \emph{FA-CLI}~\cite{wang2026flashaccel} pair 36 GiB of HBM with 6 stacks of 12 dies and 24 GiB with 5 stacks of 16 dies. \rev{\emph{SPLASH}~\cite{jonnalagadda2026splash} uses the FA-CSI hardware and gives each request private superblocks for lower write amplification. SPLASH is designed for training-free sparse attention and modifies the KV selection algorithm to balance HBF reads, which impacts inference accuracy. Since it does not natively support NSA models' learned selectors, we model it favorably by assuming it reads indexer keys and main KV at the full HBF bandwidth.} When their fast tier is full, H3 and SPLASH evict least-recently-used requests to SSD and reload them on demand.

\subsection{End-to-End Performance}

\rev{
SparseHBF achieves the highest throughput of all systems at every QPS from 32 to 256, outperforming Raw HBF by $2.06\times$ on average and by up to $25.2\times$ at QPS 128. On DeepSeek-V4-Flash and MiniMax-M3, mean step TPOT drops to $0.40\times$ and $0.24\times$ that of Raw HBF; on Qwen3.8-Flash-Next and GLM-5.3-Flash, TPOT stays close to Raw HBF and the gain comes from serving more requests per step.
}

\rev{
Selective KV write gives the largest gains: it cuts the program wait per step on DeepSeek-V4-Flash from 173~ms to 40~ms and keeps MiniMax-M3's selected KV in HBF instead of SSD, yielding the $25.2\times$ peak gain. For agentic traces, prefix-aware routing adds $1.22\times$ throughput on top. Request-aware indexer striping and layer-lookahead prefetching add smaller gains.
}

\rev{
FA-CSI and FA-CLI have fewer HBF dies and read sparse KV with the same plane imbalance as Raw HBF; SparseHBF outperforms them by $2.44\times$ and $2.36\times$. H3 and SPLASH perform well only while KV fits in their fast tier; once it overflows, evicted requests compete for the 50~GB/s SSD link, raising TPOT by tens to hundreds of times. SparseHBF outperforms H3 by $7.13\times$ and SPLASH by $3.04\times$.
}

\subsection{Ablation Study}
\begin{table}[t]
\centering
\caption{Cumulative ablation on LongBench-512K at QPS 128. Values are system throughput normalized to Raw HBF.}
\label{tab:ablation}
\begin{adjustbox}{max width=\columnwidth}
\begin{tabular}{lrr}
\toprule
\textbf{Configuration} & \textbf{DeepSeek-V4-Flash} & \textbf{MiniMax-M3} \\
\midrule
Raw HBF                   & $1.00\times$  & $1.00\times$  \\
+ Selective KV write      & $2.21\times$  & $20.01\times$ \\
+ Indexer striping        & $4.56\times$  & $20.99\times$ \\
+ Lookahead prefetch      & $4.61\times$  & $21.11\times$ \\
\bottomrule
\end{tabular}
\end{adjustbox}
\end{table}

Table~\ref{tab:ablation} adds the three techniques one at a time to Raw HBF on LongBench-512K at QPS 128 for the two models with the largest end-to-end gains. Each technique improves throughput on both models.
\rev{\textbf{Selective KV write} gives the largest gain: on MiniMax-M3 it cuts main KV reads from SSD from 395~TB to 3.6~TB, raising throughput by $20.0\times$, and on DeepSeek-V4-Flash it cuts program wait per step from 173~ms to 40~ms, raising throughput by $2.21\times$.}
\textbf{Request-aware indexer striping} adds $2.06\times$ on DeepSeek-V4-Flash by cutting average indexer read time per step from 47~ms to 16~ms; MiniMax-M3 gains only $1.05\times$ because its 128-token blocks already fill whole pages.
\textbf{Layer-lookahead prefetching} adds $1.01\times$ on both models, shortening the main KV read phase by about 4\%.

\subsection{Analysis \& Discussions.}

Fig.~\ref{fig:perf-analysis} compares Raw HBF and SparseHBF on the metric each technique targets. Effective bandwidth is the bytes requested by sparse attention divided by the per-GPU HBF read service time.

\textbf{Selective KV write.} We define the write stall as the share of step time that reads wait on the critical path for HBF programs. With selective KV write, write stall percentage drops from 31.4\% to 18.7\% in average. MiniMax-M3 drops the least, from 50.4\% to 39.5\%, because SparseHBF shortens its other step costs so much that HBF programs remain the main cost.

\textbf{Request-aware indexer striping.} Request-aware indexer striping raises the indexer key bandwidth from 1.4 TB/s to 4.0 TB/s ($2.9\times$) in average, as plane imbalance falls from 2.36 to 1.19 and page utilization rises from 0.63 to 1.00. MiniMax-M3 gains only $1.4\times$ because its indexer keys already fill whole pages.

\textbf{Layer-lookahead KV prefetching.} With 64 requests per GPU, prefetching raises the main KV bandwidth by $1.40\times$ on average by serving 54\% of the requested main KV from the DRAM staging buffer through otherwise idle read slots. MiniMax-M3 gains the least because its Raw HBF reads already reach 4.0 TB/s.

\textbf{Write amplification \& endurance.} We measure the write amplification factor (WAF) and device lifetime for MiniMax-M3, the model that writes the most KV, on FreeInference at QPS 128. The average WAF, counting host programs plus GC copies, is 1.20, and each GPU programs 1.36~GB/s into HBF on average. Assuming 100K P/E cycles for SLC and wear spread evenly over the 2.45~TB of KV capacity per GPU, the HBF lasts about 5.7 years under continuous operation, which is long enough for practical deployment.

\section{Conclusion}
SparseHBF is a KV management system for native sparse attention models on HBF-backed decode nodes.
It tackles read-blocking slow writes, imbalanced indexer key reads, and low bandwidth utilization under sparse selection.
Prefill-Guided Selective KV Write writes only frequently selected KV, Request-Aware Indexer Striping balances each request's indexer keys across planes, and Opportunistic Layer-Lookahead KV Prefetching prefetches KV for later layers into idle read slots.
\rev{On four production models, SparseHBF improves throughput over HBFlex by $2.06\times$ on average and up to $25.2\times$, and outperforms H3, FlashAccel, and SPLASH by $2.36$--$7.13\times$.}

\clearpage
\bibliographystyle{IEEEtran}
\bibliography{reference}

\end{document}